\newif\ifMDPI
\IfFileExists{Definitions/mdpi.cls}{%
  \MDPItrue
\documentclass[galaxies,review,preprints,pdftex,moreauthors]{Definitions/mdpi}
}{%
  \MDPIfalse
  \documentclass[11pt,a4paper]{article}
}

\ifMDPI
  \firstpage{1}
  \pubvolume{1}
  \issuenum{1}
  \articlenumber{0}
  \pubyear{2026}
  \copyrightyear{2026}
  \datereceived{}
  \daterevised{}
  \dateaccepted{}
  \datepublished{}
  \AtBeginDocument{%
    \nolinenumbers
    \renewcommand{\linenumbers}{}%
  }
\else
  \usepackage[T1]{fontenc}
  \usepackage[utf8]{inputenc}
  \usepackage[a4paper,margin=2.35cm]{geometry}
  \usepackage{lmodern}
  \usepackage{graphicx}
  \usepackage{booktabs,tabularx,array,multirow}
  \usepackage{amsmath,amssymb}
  \usepackage{float}
  \usepackage{subcaption}
  \usepackage{microtype}
  \usepackage[authoryear,round]{natbib}
  \usepackage[hidelinks]{hyperref}
  \usepackage{lineno}
  \usepackage{xcolor}
  \usepackage{caption}
  \usepackage{setspace}
\fi

\graphicspath{{figures/}}
\newif\ifshowrevisions
\showrevisionsfalse
\DeclareRobustCommand{\rev}[1]{\ifshowrevisions{\bfseries\boldmath #1}\else #1\fi}

\newcommand{\ReviewTitle}{From Detection to Inference: Dust, Selection Effects, and Multiphase Gas in Dusty Star-Forming Galaxies}
\newcommand{\ReviewAbstract}{
Dusty star-forming galaxies (DSFGs) trace much of the obscured growth of stellar mass, yet turning their observed fluxes into dust and gas masses, star-formation rates, and evolutionary histories remains model dependent. We \rev{synthesise} the seven contributions to the \emph{Galaxies} Special Issue ``The Observation and Detection of Dusty Star-Forming Galaxies'' alongside recent ALMA, JWST, and radio results. We examine how dust abundance differs from attenuation at cosmic dawn; how radio and far-infrared selection, source counts, and lensing shape the observed population; and how molecular-line excitation and gas kinematics constrain the interstellar medium. Two analytic illustrations quantify the effects of dust temperature and the cosmic microwave background on millimetre detectability and the dependence of magnification bias on source-count slope. We then discuss models linking luminous DSFGs to spheroid formation in light of quiescent galaxies at high redshift and molecular gas in nearby early-type systems, without assuming a universal evolutionary path. \rev{Four observational tests are proposed, with illustrative sensitivity requirements and criteria for assessing whether competing interpretations can be distinguished.} More reliable constraints on dusty galaxy evolution will require joint analyses of survey selection, lensing, dust emission, and multiphase gas rather than treating these as independent corrections.
}

\ifMDPI
  \Title{\ReviewTitle}
  
\Author{Matteo Bonato $^{1,*}$\orcidA{}, Marcella Massardi $^{1}$}
\AuthorNames{Matteo Bonato, Marcella Massardi}
  \address{$^{1}$ INAF--Istituto di Radioastronomia and Italian ALMA Regional Centre, Via Gobetti 101, I-40129 Bologna, Italy}
  \corres{Correspondence: matteo.bonato@inaf.it}
  \abstract{\ReviewAbstract}
\else
  \title{\ReviewTitle}
  \author{Matteo Bonato\\
  \small INAF--Istituto di Radioastronomia, Via Piero Gobetti 101, 40129 Bologna, Italy\\
  \small ORCID: 0000-0001-9139-2342\\
  \small Correspondence: matteo.bonato@inaf.it}
  \date{Review manuscript for \emph{Galaxies}}
\fi

\begin{document}
\nolinenumbers
\ifMDPI\else
  \maketitle
  \begin{abstract}\ReviewAbstract\end{abstract}
  \linenumbers
\fi

\section{Introduction}

Dusty star-forming galaxies (DSFGs) are central to any realistic account of galaxy evolution because a large fraction of cosmic star formation has proceeded behind enough dust to escape an optical or ultraviolet census \citep{Madau2014,Casey2014,Hodge2020}. \rev{Although the importance of obscured star formation is well established, the key quantities usually quoted for DSFGs are not direct observables.} Dust masses depend on temperature, opacity, and optical depth; molecular-gas masses depend on excitation and the adopted conversion from line luminosity to $M_{\rm H_2}$; obscured star-formation rates depend on how dust luminosities are turned into bolometric outputs; and the intrinsic luminosities of lensed systems depend on how the source and the lens are \rev{modelled}. Even the abundance of DSFGs depends on the wavelength at which a survey selects them, the way counterparts are assigned, and the completeness corrections applied afterward.

The seven papers collected in the \emph{Galaxies} Special Issue ``The Observation and Detection of Dusty Star-Forming Galaxies'' cover this problem from complementary directions. Shchekinov and Nath discuss dust production, survival, and visibility at very early epochs \citep{Shchekinov2025}. Behiri et al. and Galluzzi et al. focus on radio/FIR selection, number counts, and survey design \citep{Behiri2024,Galluzzi2025}. Perrotta et al. review the astrochemistry and excitation of the molecular gas that fuels dusty star formation \citep{Perrotta2024}. Giulietti et al. and Cueli et al. examine strong lensing and cosmic magnification, respectively \citep{Giulietti2024,Cueli2025}. Ruffa and Davis shift the discussion to the local Universe by reviewing ALMA observations of molecular gas in early-type galaxies (ETGs) \citep{Ruffa2024}. Considered separately, these are papers about different techniques and different redshift ranges. Taken together, they outline a broader point: the present challenge is not simply to detect more dusty galaxies, but to infer their physical properties in a way that respects the selection function, the source structure, and the multiphase nature of the interstellar medium.

This review is therefore \rev{organised} around three linked questions. First, when dust appears to emerge or disappear, what is actually changing: the amount of dust, its temperature, or its geometry relative to the starlight? Second, how do radio/FIR selection, source counts, and lensing alter the galaxies that enter our samples? Third, how robustly can continuum, spectral-line, and kinematic measurements be translated into dust, gas, and evolutionary constraints? We \rev{synthesise} the common systematic uncertainties across these studies and evaluate observational strategies to mitigate them.

The two quantitative illustrations included here highlight complementary limitations: \rev{the temperature and cosmic microwave background (CMB) dependence of dust-continuum measurements}, and the dependence of magnification bias on the slope of the intrinsic source counts. The adopted parameters are illustrative and do not describe a particular observed galaxy sample.

\section{Dust at early times: abundance, temperature, or geometry?}

The review by \citet{Shchekinov2025} addresses one of the most debated questions in current galaxy evolution: how galaxies only a few hundred million years after the Big Bang can already show evidence for dust. \rev{The dust content of galaxies in the early Universe is not determined by stellar production alone. Condensation in supernova ejecta, destruction by reverse shocks, grain growth in the ISM, acceleration of dust grains by radiation pressure, and feedback-driven transport all affect the dust budget or its spatial distribution.} A galaxy may therefore appear relatively unobscured in the rest-frame UV without being chemically pristine, and a luminous FIR source need not imply that stellar dust factories alone explain the inferred dust mass. Models of REBELS galaxies illustrate the uncertainty: stellar ejecta and dust destruction can account for much of the ensemble in one framework, although the highest inferred dust-to-stellar mass ratios remain challenging \citep{Dayal2022}.

The REBELS survey provides a useful example: Inami et al. \citep{Inami2022} reported 18 dust-continuum detections among 49 UV-bright galaxies at $z>6.5$, combining the 40 targets of the main REBELS programme with earlier pilot observations. The detection fraction illustrates the diversity of dust emission even among luminous, UV-selected galaxies. Reconstructions of dust-obscured star formation at $z\simeq7$ likewise depend on stellar mass, source selection and the assumed dust SED \citep{Algera2023}. 
\citet{Shchekinov2025} discuss indications of a rapid change in dust attenuation between $z\simeq10.5$ and $z\simeq9.5$, and examine several mechanisms that might account for the low attenuation inferred at earlier epochs. Among these, radiation pressure from intense star formation could displace dust away from the regions producing the observed UV emission. Such processes would allow a galaxy to appear relatively unobscured without necessarily requiring a negligible dust content. \rev{The same review examines a mechanically driven alternative: clustered supernovae inflate a supershell that fragments through the Rayleigh--Taylor instability, concentrating gas and dust into dense clumps and filaments and opening low-optical-depth sightlines. In the simulations discussed by \citet{Shchekinov2025}, this transparent phase is transient and depends on the supernova history and grain-size distribution; the calculations do not establish its prevalence among galaxies at $z>10$.}
JWST observations have provided further constraints on dust attenuation at the earliest epochs. From the UV continuum slopes of galaxies selected predominantly with NIRCam, \citet{Cullen2024} found that the mean slope becomes significantly bluer between $z\simeq9.5$ and $z\simeq11.5$, approaching the value expected for nearly dust-free stellar populations. More recent NIRSpec observations by \citet{Tang2026} broadly support low average attenuation at $z>9$, but also reveal a small population with relatively red UV slopes. These colours may indicate moderate dust attenuation, although a strong nebular-continuum contribution provides an alternative explanation. The available evidence therefore suggests an evolution in the UV properties of early galaxies, but does not establish a sharp or universal transition in dust abundance at $z\simeq9$--10.

\rev{Millimetre observations provide a complementary constraint on dust abundance, although the conversion from flux to dust mass is itself temperature dependent.} In the optically thin limit, the observed flux density at frequency $\nu_{\rm obs}$ can be written as
\begin{equation}
S_{\nu_{\rm obs}} \simeq \frac{(1+z)\,\kappa_{\nu_{\rm rest}}\,M_{\rm d}}{D_{\rm L}^{2}}\left[B_{\nu_{\rm rest}}\!\left(T_{\rm d}(z)\right)-B_{\nu_{\rm rest}}\!\left(T_{\rm CMB}(z)\right)\right],
\label{eq:dust}
\end{equation}
\rev{Here $S_{\nu_{\rm obs}}$ is the observed flux density, $z$ is redshift, $D_{\rm L}$ is the luminosity distance, $M_{\rm d}$ is the dust mass, and $B_\nu(T)$ is the Planck function. The rest-frame frequency is $\nu_{\rm rest}=(1+z)\nu_{\rm obs}$ and $\lambda_{\rm rest}=c/\nu_{\rm rest}$, where $c$ is the speed of light. The mass absorption coefficient $\kappa_{\nu_{\rm rest}}=\kappa_{850}(850\,\mu{\rm m}/\lambda_{\rm rest})^\beta$ is defined per unit dust mass, with normalisation $\kappa_{850}$ and emissivity index $\beta$. $T_{\rm d}(z)$ is the dust temperature and $T_{\rm CMB}(z)=T_{\rm CMB,0}(1+z)$ is the cosmic microwave background (CMB) temperature.} Following \citet{daCunha2013}, the dust temperature including CMB heating can be approximated as
\begin{equation}
T_{\rm d}(z)=
\left[
T_{\rm d,0}^{4+\beta}
+
T_{\rm CMB,0}^{4+\beta}
\left((1+z)^{4+\beta}-1\right)
\right]^{1/(4+\beta)},
\label{eq:tdcmb}
\end{equation}
\rev{where $T_{\rm CMB,0}=2.7255\,{\rm K}$ is the present-day CMB temperature and $T_{\rm d,0}$ is the equilibrium dust temperature at $z=0$ for the same non-CMB heating field. Equation~(\ref{eq:dust}) assumes optically thin, single-temperature emission, and Equation~(\ref{eq:tdcmb}) assumes equilibrium heating with a power-law emissivity. The optically thin and single-temperature approximations may become inadequate in compact starbursts, especially near the far-infrared SED peak.} Dust masses inferred from a single continuum measurement consequently remain sensitive to temperature, opacity, optical depth, and the background against which the dust is observed.

\begin{figure}[H]
\centering
\includegraphics[width=0.84\textwidth]{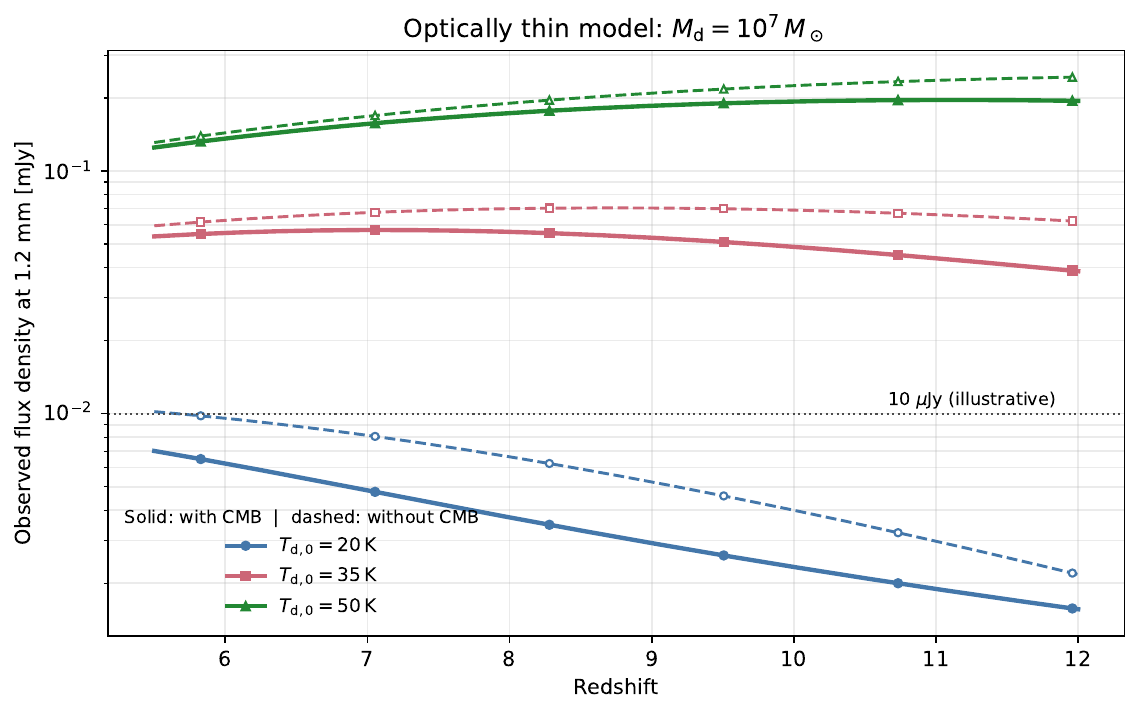}
\caption{Predicted observed 1.2\,mm flux density as a function of redshift for $M_{\rm d}=10^7\,M_\odot$ and three intrinsic dust temperatures. Solid curves include CMB heating and background subtraction following \citet{daCunha2013}, while dashed curves show the corresponding hypothetical emission without either CMB effect. The calculation assumes $T_{\rm CMB,0}=2.7255\,{\rm K}$, $\beta=2$, $\kappa_{850}=0.077\,{\rm m^2\,kg^{-1}}$, $H_0=67.7\,{\rm km\,s^{-1}\,Mpc^{-1}}$, and $\Omega_{\rm m}=0.31$. The horizontal dotted line marks an illustrative flux density of $10\,\mu{\rm Jy}$, not an instrumental sensitivity forecast. The model assumes optically thin dust and a single power-law opacity; these approximations become increasingly uncertain at the shortest rest-frame wavelengths sampled by the figure, which reach approximately $92\,\mu{\rm m}$ at $z=12$. The intrinsic temperature $T_{\rm d,0}=20\,{\rm K}$ is lower than $T_{\rm CMB}(z)$ above $z\simeq6.3$, but the CMB-heated temperature used in the solid curve is not. \rev{Temperature is identified by marker shape as well as colour.}}
\label{fig:cmbflux}
\end{figure}

Figure~\ref{fig:cmbflux} illustrates the combined effects of dust temperature and the CMB on the observed 1.2\,mm continuum. \rev{The curves are calculated from Equations~(\ref{eq:dust}) and (\ref{eq:tdcmb}). The temperature dependence is substantial even without the CMB}, while the additional loss of contrast becomes particularly relevant for cold dust. For example, at $z=7$ and $T_{\rm d,0}=20\,{\rm K}$, the predicted flux density is reduced from approximately $8.1$ to $4.8\,\mu{\rm Jy}$ when CMB heating and background contrast are included. The corresponding reduction is considerably smaller for warmer dust. A faint continuum measurement or non-detection therefore cannot be interpreted as a dust-mass constraint without specifying the temperature distribution. This uncertainty is particularly relevant when comparing UV-selected galaxies across the reionization era, although the proposed change in dust attenuation near $z\simeq9$--10 remains a separate observational question.

An additional difficulty is that dust temperature is rarely measured directly in the faintest systems. At $z\simeq7$, efforts to combine [C\,\textsc{ii}] measurements with the underlying continuum have begun to constrain the temperature distribution, but the result remains conditional on assumptions about the dust geometry and the relation between [C\,\textsc{ii}] and the radiation field \citep{Sommovigo2022}. \rev{ALMA surveys of $z\simeq6$ quasar hosts have shown how [C\,\textsc{ii}] and continuum imaging can constrain the spatial distribution of gas and dust \citep{Decarli2018,Venemans2020}. These luminous AGN hosts are not representative of UV-selected reionization-era galaxies, and a resolved line and a single continuum band do not uniquely determine the dust temperature.} Measurements over several widely separated rest-frame wavelengths would help most, provided the continuum is resolved well enough to establish whether warm compact dust and more diffuse material are being mixed. For that reason, deeper observations of a single band are not always the most efficient next step.

The most discriminating observations are joint measurements rather than individual continuum detections. Rest-frame UV/optical data constrain attenuation and the stellar continuum; (sub)millimetre data constrain the reprocessed emission; and independent information on metallicity, gas content, or the size of the emitting region helps to distinguish truly small dust masses from modest masses distributed in a geometry with a low covering fraction. \rev{Grain processing adds another uncertainty: simulations of supernova remnants show preferential destruction of small grains by sputtering, while sufficiently large grains may escape into the ISM \citep{Slavin2020}. Changes in the grain-size distribution can alter UV extinction per unit dust mass, although the survival fractions depend on composition and shock conditions. A weak dust-continuum signal is not, by itself, evidence for a small dust mass. Joint constraints on attenuation, emission and geometry are thus particularly important.}

\section{Selection, source counts, and the radio--FIR connection}

Understanding the DSFG population requires evaluating how observational selection functions shape survey samples. \rev{Long-wavelength dust-continuum surveys benefit from the negative $K$-correction, which makes luminous DSFGs comparatively easy to detect across a broad redshift interval.} Radio observations provide a complementary selection window that is unaffected by dust extinction and can yield accurate source positions. For synchrotron emission described by $S_\nu\propto\nu^{\alpha_{\rm r}}$, the monochromatic flux density at a fixed observed frequency scales as $(1+z)^{1+\alpha_{\rm r}}/D_{\rm L}^{2}$ for a fixed rest-frame luminosity at that frequency. With a typical spectral index $\alpha_{\rm r}\simeq-0.7$, the explicit redshift-dependent spectral factor is only $(1+z)^{0.3}$. This is much weaker than the negative $K$-correction characteristic of the submillimetre dust continuum. \rev{The synchrotron-only approximation is increasingly inadequate at high rest-frame frequency. At $z=10$, observations at 1--2 GHz sample 11--22 GHz in the rest frame. For illustration, a thermal fraction of 10\% at rest-frame 1.4 GHz and optically thin free--free and synchrotron slopes of $-0.1$ and $-0.7$ imply thermal fractions of about 28\% and 37\% at 11 and 22 GHz, respectively. These fractions follow from adding the two power laws, not from a measurement of $z=10$ DSFGs. Inverse-Compton losses against the CMB can further suppress synchrotron emission, depending on the magnetic field and other electron cooling processes \citep{Murphy2009,Murphy2011}. A single spectral index is therefore insufficient for extrapolating the radio emission of the highest-redshift systems.} Radio-selected samples are therefore subject to a different redshift dependence and may include both star-formation-related emission and AGN contributions. These windows are therefore complementary rather than redundant.

\rev{The complementarity between radio and (sub)millimetre observations is the central message of} \citet{Behiri2024}. \rev{Their comparison of survey strategies highlights the trade-off between area, radio depth and ancillary wavelength coverage.} A deep radio field can recover dusty systems that would be difficult to identify from the FIR alone, while ALMA follow-up can anchor the long-wavelength side of the SED. The improvement is quantified by \citet{Behiri2024} using a sample of 60 ATCA sources detected at 2.1 GHz with H-ATLAS counterparts. Through simulated SED fitting, they show that adding ALMA Band 1 and Band 6 measurements reduces the uncertainties on several fitted parameters, including the synchrotron spectral index, photometric redshift, and dust temperature. \rev{The forecast is conditional on the adopted synchrotron, free--free and greybody SEDs and the assumed ALMA noise. Because the 60 sources already have radio and H-ATLAS counterparts, it does not quantify the completeness of a blind DSFG census.} For wide infrared surveys, angular resolution and source confusion can also determine whether a physically complete population can be assembled; high-resolution far-infrared survey strategies have been studied explicitly by \citet{Bonato2024ApJ}. 

\rev{Once candidate samples have been assembled, the efficiency of their millimetre follow-up becomes an additional constraint on survey design. \citet{Behiri2024} also consider the ALMA Wideband Sensitivity Upgrade (WSU).} The gain provided by the WSU depends on the observing mode. ALMA's staged WSU is designed initially to double the instantaneous bandwidth, with a longer-term goal of a factor of four. According to the observatory, the early phase should deliver at least a threefold increase in continuum mapping speed and at least a twofold improvement in spectral-line imaging speed; much larger speed-ups concern particular high-spectral-resolution scans rather than all observing modes \citep{ALMAWSU2026}. \rev{A faster follow-up programme can expand the subset with well-constrained SEDs or line measurements, but it does not recover objects missed by the parent selection.}

These issues reappear in the radio counts assembled by \citet{Galluzzi2025}. Their updated repository of sub-mJy extragalactic radio counts, spanning roughly 150 MHz to 10 GHz, shows that the faint-source regime is limited as much by resolution, completeness, and flux-density boosting as by raw sensitivity. \rev{Comparisons with population models must account for the resolution and completeness of the contributing surveys.} In practice, an apparent change in the number counts can reflect a different mixture of star-forming galaxies and radio-quiet AGN, but also a different treatment of resolved low-surface-brightness emission. \rev{The 1.4 GHz source counts and luminosity functions derived in the Lockman Hole \citep{Bonato2021MNRAS} provide an example of these population and completeness issues. The compilation of \citet{Galluzzi2025} combines measurements with heterogeneous angular resolutions, noise and correction schemes; total counts alone cannot determine the relative contributions of star-forming galaxies and radio-quiet AGN.} The authors also discuss \rev{polarised} source counts as a complementary means of \rev{characterising} the radio population, although the available \rev{polarisation} measurements remain limited at the faintest flux densities.

The connection between source counts and galaxy evolution can be made more explicit through the hybrid model developed by \citet{Cai2013}. In this framework, the infrared population at $z\gtrsim1.5$ is largely described by forming proto-spheroidal galaxies, whose star formation and black-hole growth are regulated by baryonic processes and feedback, whereas lower-redshift infrared galaxies are treated primarily through a phenomenological model of late-type systems. This approach reproduces multi-wavelength luminosity functions and number counts, including the steep rise observed at submillimetre wavelengths. In this model, the transition from approximately Euclidean to much steeper (sub)millimetre counts is associated with the increasing contribution of rapidly evolving proto-spheroidal galaxies at $z\gtrsim1.5$, whose visibility is enhanced by the strongly negative submillimetre $K$-correction. The model also predicts a wavelength-dependent contribution of different galaxy populations to the cosmic infrared background. \rev{The physical component assumes an approximately in situ phase of baryonic evolution in newly formed dark-matter haloes, with cooling, star formation, black-hole accretion and feedback described by coupled equations. Luminosity functions are computed from halo formation rates and model luminosity histories, then translated to observing bands using adopted SED templates. Its fit to infrared counts and background fluctuations tests this population-level prescription, not the dynamical history of each submillimetre galaxy (SMG). A different approach by \citet{Hayward2013} combines semi-empirical galaxy populations with hydrodynamical merger and disc simulations and dust radiative transfer; it allows isolated discs, merger-induced starbursts and blended pairs to contribute in different proportions depending on flux density. Thus similar counts can arise from distinct population mixtures.} \rev{Joint comparisons with number counts, redshift distributions and background fluctuations can therefore constrain the population mixtures allowed by evolutionary models.}

A population visible in a long-wavelength dust survey can consequently remain below a deep radio threshold, particularly at high redshift. This matters when building the joint sample used to measure the infrared--radio relation: \rev{treating missing radio counterparts as random can mask a redshift- and SED-dependent selection effect.}

The radio--FIR connection is often \rev{summarised} by a parameter such as
\begin{equation}
q_{\rm TIR}=\log_{10}\!\left[\frac{L_{\rm IR}/(3.75\times10^{12}\,\mathrm{Hz})}{L_{1.4\,\rm GHz}}\right],
\label{eq:qir}
\end{equation}
\rev{In Equation~(\ref{eq:qir}), $q_{\rm TIR}$ is the dimensionless logarithmic total infrared-to-radio ratio, $L_{\rm IR}$ is the integrated 8--1000 $\mu$m luminosity and $L_{1.4\,\rm GHz}$ is the rest-frame monochromatic radio luminosity at 1.4 GHz (e.g., W and W Hz$^{-1}$, respectively). The conventional normalisation $3.75\times10^{12}$ Hz puts the two luminosities in comparable units.} As \citet{Delhaize2017} showed, $q_{\rm TIR}$ is best treated as a population distribution with intrinsic scatter. Its apparent redshift evolution can depend on sample definition, AGN contamination, and the different $K$-corrections of the radio and FIR selections. A further complication is that $q_{\rm TIR}$ correlates with stellar mass and star-formation properties, so a shift in the mix of galaxies entering the sample can mimic an evolutionary trend \citep{Delvecchio2021}. This is why radio/FIR measurements are most informative when they are embedded in a forward model that includes censoring, cross-identification, and the relevant selection functions.

\section{Lensing: microscope, filter, and cosmological probe}

The two lensing papers in the Special Issue are complementary by design. \rev{\citet{Giulietti2024} review the use of strong gravitational lensing to investigate the morphology and physical properties of DSFGs at high spatial resolution.} \citet{Cueli2025} review cosmic magnification as a statistical cross-correlation signal between foreground and background populations. Gravitational lensing affects which galaxies enter flux-limited samples and can bias inferred luminosities or line ratios when emission from different regions is magnified by different amounts.

\rev{In strongly lensed systems, magnification makes} intrinsically faint or compact systems accessible to spectroscopy and high-resolution imaging, while spatially stretched images can reveal internal structure that would otherwise be unresolved. Yet the inferred properties can be biased if the source is assigned a single magnification factor. Dust continuum, molecular-line, and stellar emission may originate from regions with different spatial distributions and therefore experience different effective magnifications. This differential magnification can affect some molecular-line ratios and the inferred relative contributions of star formation and AGN activity, particularly when compact components lie close to lensing caustics \citep{Serjeant2012}. \rev{Unequal magnification of gas and star-forming regions can also introduce scatter or bias in the inferred molecular Kennicutt--Schmidt relation and in empirical estimates of $X_{\rm CO}=N({\rm H_2})/I_{\rm CO}$, where $N({\rm H_2})$ is the molecular hydrogen column density and $I_{\rm CO}$ is the velocity-integrated CO(1--0) brightness. For example, when a dust-based gas mass is proportional to dust luminosity, correcting that mass and the CO luminosity with the same magnification biases the apparent conversion factor by the ratio of their effective magnifications. The sensitivity of the molecular star-formation law to gas definitions and conversion assumptions is discussed by \citet{Semenov2019}; differential lensing is an additional observational effect.} As discussed by \citet{Giulietti2024}, high-resolution (sub)millimetre imaging and JWST near- and mid-infrared observations provide complementary views of the dust, gas, and stellar components, while future sensitive radio observations with SKAO offer further opportunities to identify and characterize lensed systems. Accurate source reconstruction is therefore essential not only for recovering intrinsic luminosities, but also for interpreting the physical properties of strongly lensed DSFGs. \rev{The facilities surveyed by \citet{Giulietti2024} offer this opportunity, but a bright, strongly lensed sample preferentially selects particular source sizes, positions and luminosities; it cannot be assumed to represent unlensed DSFGs without a lens-selection model.}

Cosmic magnification uses the same physics in a different limit. If the cumulative intrinsic counts satisfy $N(>S)\propto S^{-\alpha}$, then magnification changes the observed counts to
\begin{equation}
 n_{\rm obs}(>S)=\mu^{\alpha-1}n_{\rm int}(>S),
 \qquad
 \frac{\delta n}{n}\simeq 2(\alpha-1)\kappa \quad \ifshowrevisions\boldsymbol{(|\kappa|,|\gamma|\ll 1)}\else (|\kappa|,|\gamma|\ll 1)\fi,
 \label{eq:magnification}
\end{equation}
\rev{Here $N(>S)$ denotes cumulative counts above flux density $S$, $\alpha=-d\ln N(>S)/d\ln S$ is the negative logarithmic slope of the cumulative counts, $n_{\rm int}$ and $n_{\rm obs}$ are intrinsic and observed surface densities, and $\mu$ is the absolute magnification. In the weak-lensing limit $\mu\simeq1+2\kappa$, where $\kappa$ is the convergence and $\gamma$ the shear (both small); $\delta n/n=(n_{\rm obs}-n_{\rm int})/n_{\rm int}$ \citep{Bartelmann2001}.} The sign and amplitude of the signal depend directly on the count slope, which means that the same selection uncertainties that matter for population studies also propagate into magnification measurements. \rev{\citet{Cueli2025} examine the dependence of the inferred magnification signal on these quantities.} Cross-correlations between foreground galaxies and high-redshift \emph{Herschel} sources contain real information on galaxy--matter clustering and cosmological parameters, but the inference depends on how the count slope, redshift distributions, field-to-field variance, and covariance are handled. As reviewed by \citet{Cueli2025}, these uncertainties also affect cosmological parameter estimation. In analyses of GAMA/H-ATLAS cross-correlations, the assumed slope of the background counts is particularly important because of \rev{its degeneracy with $\sigma_8$ (the present-day rms linear matter-density contrast in spheres of comoving radius $8h^{-1}$ Mpc, with $h=H_0/(100\,\mathrm{km\,s^{-1}\,Mpc^{-1}})$), while differences among survey fields can shift the inferred value of $\Omega_{\rm m}$, the present-day matter density parameter.} Cosmic magnification is therefore sensitive to cosmological information, but extracting it reliably requires accurate source-count calibration and careful treatment of sample variance.

\begin{figure}[H]
\centering
\includegraphics[width=0.84\textwidth]{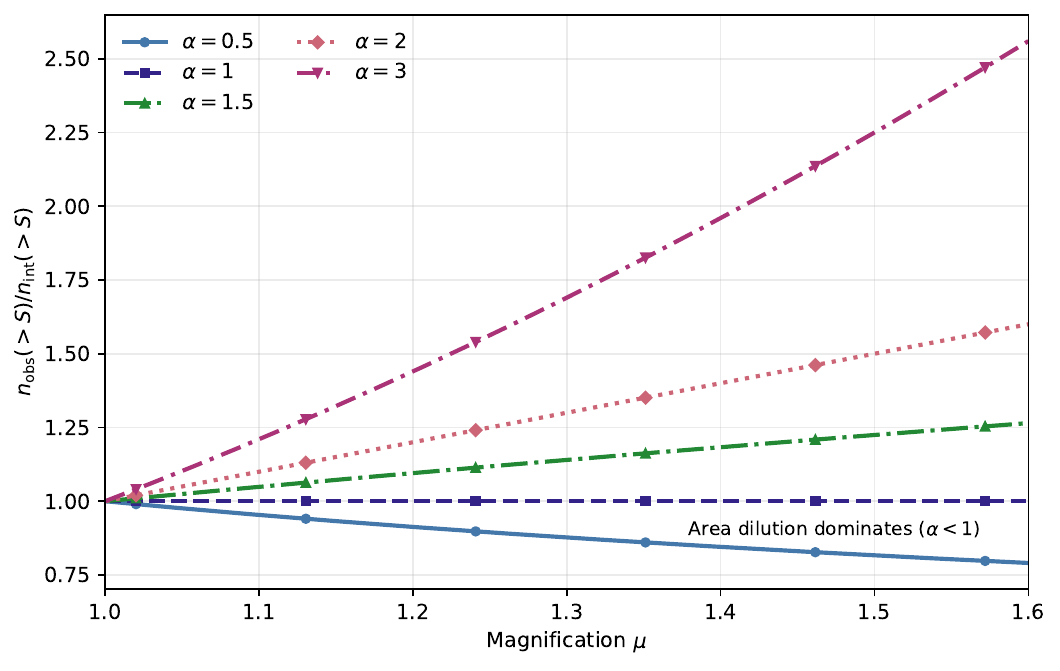}
\caption{Magnification bias for \rev{idealised} cumulative power-law counts, $N(>S)\propto S^{-\alpha}$, giving $n_{\rm obs}/n_{\rm int}=\mu^{\alpha-1}$. \rev{The plotted relation is the local magnification-bias expression for power-law counts (not an integrated strong-lens multiple-image census); its linear approximation applies for $|\kappa|,|\gamma|\ll1$. Line styles and symbols identify the slopes independently of colour.} The curves illustrate the dependence on count slope and are not measurements of the DSFG population.}
\label{fig:magbias}
\end{figure}

Figure~\ref{fig:magbias} illustrates the dependence of magnification bias on the slope of the cumulative source counts. \rev{For $\alpha>1$, the increase in the number of sources boosted above a fixed flux threshold outweighs the dilution in observed surface density caused by the stretching of solid angle by a factor $\mu$; for $\alpha<1$, the observed surface density decreases.} The plotted relation $\mu^{\alpha-1}$ is exact for power-law counts over the relevant flux interval, whereas the approximation $\delta n/n\simeq2(\alpha-1)\kappa$ applies only in the weak-lensing limit. For differential counts $dN/dS\propto S^{-\beta_{\rm c}}$, the corresponding slope is $\beta_{\rm c}=\alpha+1$. The importance of steep submillimetre counts for strong-lens selection is illustrated by \citet{Cai2013}, whose model reproduces the observed counts of bright lensed sources by combining the intrinsic galaxy population with a distribution of lensing magnifications. \rev{An observational demonstration predates that model: \citet{Negrello2010} used bright Herschel 500-$\mu$m sources, after excluding nearby galaxies and radio-bright contaminants, to identify a sample of strongly lensed galaxies.}

\rev{The two regimes require different controls on systematic errors. Strong-lens analyses need multi-band imaging and joint source--lens modelling; magnification analyses require homogeneous catalogues, reliable redshift separation and calibrated source counts. In particular, radio-loud contaminants in bright (sub)millimetre catalogues \citep{Bonato2019ALMA} can alter the effective background count slope or introduce foreground correlations. Such contaminants must be removed or explicitly modelled before interpreting Equation~(\ref{eq:magnification}). Even a clean background sample is subject to field variance and uncertainties in the foreground halo occupation, as discussed by \citet{Cueli2025}.}

\section{From continuum fluxes to the multiphase interstellar medium}

The dust continuum gives a measure of reradiated stellar and, sometimes, AGN power, but its interpretation as a star-formation tracer requires care. \rev{In nearby galaxies, the $L_{\rm IR}$--SFR relation is not strictly linear at low infrared luminosities, where a larger fraction of young-star light may escape without being absorbed and older stars may contribute to dust heating \citep{Bell2003,Bonato2024Galax}. CO and infrared luminosities remain correlated over a broad dynamic range, but neither a fixed slope nor a universal gas depletion time follows from this correlation.} These local results illustrate why applying a single luminosity-to-SFR conversion across distinct galaxy populations can be misleading.

The continuum alone cannot establish how the molecular gas is distributed among phases, how efficiently it forms stars, or which heating mechanism dominates. These are the questions tackled by \citet{Perrotta2024}. Their review is a reminder that interpreting molecular lines in DSFGs is a genuinely multiparameter problem. Even CO, the most widely used tracer of molecular gas, requires excitation corrections when transitions above CO(1--0) are observed, together with a CO-to-molecular-gas conversion factor, $\alpha_{\rm CO}$, through $M_{\rm mol}=\alpha_{\rm CO}L'_{\rm CO(1-0)}$ \citep{Carilli2013}. With the conventional inclusion of helium, the adopted factor can range from values near $0.8\,M_\odot\,(\mathrm{K\ km\ s^{-1}\ pc^{2}})^{-1}$ in merger-like starbursts to values near $4.3$ in more quiescent conditions \citep{Bolatto2013,Perrotta2024}. A factor of about five in the conversion factor is already enough to turn an apparently secure depletion time into a much less decisive statement. \rev{Here $M_{\rm mol}$ includes helium and $L'_{\rm CO(1-0)}$ is the CO(1--0) brightness-temperature luminosity. The molecular Kennicutt--Schmidt relation, $\Sigma_{\rm SFR}\propto\Sigma_{\rm mol}^{N_{\rm KS}}$, links star-formation and molecular-gas surface densities. Its fitted slope $N_{\rm KS}$ need not be unity. At cloud scales, the slopes of molecular-cloud scaling relations depend on the cloud definition, CO-bright versus CO-dark gas, projection and resolution \citep{Khoperskov2016,Duarte2016,Pan2016}. These results caution against translating CO luminosities into a universal star-formation law; they do not directly measure the global infrared--SFR slope.}

Additional species bring additional leverage, but also additional degeneracies. HCN, HCO$^+$, H$_2$O, and selected atomic fine-structure lines are sensitive to density, radiation field, cosmic-ray ionization, and abundance patterns. \rev{As discussed by \citet{Perrotta2024}, enhanced cosmic-ray ionization can modify molecular abundances, including that of CO. Intense far-UV fields near massive stars also alter photodissociation and heating in cloud surfaces, as illustrated by studies of RCW 49 \citep{Tiwari2022}. Chemical calculations for diffuse clouds show that ratios such as OH/CO and HCO$^+$/CO respond to the ionization rate as well as density and shielding \citep{Luo2023}. These abundance ratios are not themselves emission-line ratios. Extrapolating such results to the dense, highly obscured phases of DSFGs requires appropriate chemical and radiative-transfer models; a single line ratio generally cannot distinguish abundance changes from excitation.} At high redshift, the CMB introduces a further complication by affecting both molecular excitation and the observed line contrast. The most informative molecular-line analyses fit several transitions jointly, allow for multiple gas components, and carry the uncertainty in excitation and abundance all the way to the final inference.

The relevance of this section to the rest of the Special Issue is immediate. The continuum, the radio emission, and the line diagnostics should be treated as mutually constraining rather than independent. A short gas depletion time inferred from a lensed DSFG is much more convincing if the gas mass survives changes in $\alpha_{\rm CO}$, if the excitation analysis accounts for multiple components, and if the adopted magnification is justified for both continuum and line emission. Discrepancies between these tracers may reflect assumptions about excitation, conversion factors or, in lensed systems, differential magnification.

To \rev{summarise} these linked uncertainties, Table~\ref{tab:systematics} lists the dominant systematics affecting the main inferred quantities discussed across the Special Issue. The aim of the table is not to be exhaustive, but to place the most consequential assumptions on the same footing.

\begin{table}[H]
\centering
\caption{Dominant systematic uncertainties in the physical quantities most often inferred for DSFGs. Numerical values are intended as representative scales, not immutable constants.}\label{tab:systematics}
\small
\renewcommand{\arraystretch}{1.25}
\begin{tabularx}{\textwidth}{@{}p{0.22\textwidth}XX@{}}
\toprule
\textbf{Quantity} & \textbf{Main systematic uncertainty} & \textbf{Representative scale and examples}\\
\midrule
Dust mass $M_{\rm d}$ & Dust temperature, opacity law, optical depth, CMB contrast & At $z=7$, adopting $T_{\rm d,0}=50$ rather than 35 K changes the dust mass inferred from a fixed 1.2\,mm flux density by a factor of approximately 2.7 in the illustrative optically thin model of Figure~\ref{fig:cmbflux}. \rev{At fixed temperature and emissivity shape, doubling the opacity normalisation halves the inferred mass; optical depth adds further uncertainty \citep{Galliano2022}.}\\
Obscured SFR and $q_{\rm TIR}$ & Radio/FIR $K$-corrections, AGN contamination, intrinsic scatter & Apparent redshift trends in $q_{\rm TIR}$ can be driven by sample selection and the changing mix of galaxy populations \citep{Delhaize2017,Delvecchio2021}.\\
Molecular-gas mass $M_{\rm gas}$ & Excitation correction and $\alpha_{\rm CO}$ & The commonly adopted range \rev{$\alpha_{\rm CO}\simeq0.8$--$4.3$ in units of $M_\odot\,(\mathrm{K\,km\,s^{-1}\,pc^2})^{-1}$} corresponds to a factor of $\sim5$ uncertainty in gas mass before lensing or abundance effects are considered \citep{Bolatto2013,Perrotta2024}.\\
Intrinsic luminosity of lensed DSFGs & Differential magnification and lens-model degeneracy & \rev{Continuum, CO and stellar emission can experience different effective $\mu$, biasing line ratios, depletion times, inferred $X_{\rm CO}$ and the molecular star-formation relation \citep{Serjeant2012,Semenov2019}.}\\
Cosmic magnification signal & Count slope, redshift distributions, covariance & The signal scales directly with the slope of the background counts through Equation~(\ref{eq:magnification}) and is sensitive to sampling variance \citep{Cueli2025}.\\
Local ETG gas content & Survey depth and gas-origin ambiguity & CO detection rates are $22\pm3\%$ in ATLAS$^{\rm 3D}$ and $25^{+5.9}_{-4.4}\%$ in MASSIVE. Their detection thresholds differ: approximately $10^7$--$10^8\,M_\odot$ in ATLAS$^{\rm 3D}$, depending on distance, and $M_{\rm H_2}/M_\star\simeq0.1\%$ in MASSIVE \citep{Young2011,Davis2019}.\\
\bottomrule
\end{tabularx}
\end{table}

\section{Dusty starbursts and the problem of descendants}

The connection between high-redshift DSFGs and present-day massive spheroids is plausible, but it is often stated more strongly than the data allow. A luminous DSFG can assemble stellar mass rapidly and many local ETGs are dominated by old stars, but this does not establish a one-to-one progenitor--descendant mapping. The missing ingredients include duty cycle, merger history, structural evolution, gas replenishment, and the possibility that different parts of the quiescent population were assembled through different channels.

The massive quiescent galaxy GS-9209 at $z=4.658$ provides an important observational constraint on such evolutionary scenarios. Using JWST/NIRSpec spectroscopy, \citet{Carnall2023} confirmed its quiescent nature through strong Balmer absorption features and inferred a stellar mass of $(3.8\pm0.2)\times10^{10}\,M_\odot$, assembled over approximately 200 Myr before star formation was quenched at $z\simeq6.5$. The galaxy is remarkably compact, with an effective radius of $215\pm20$ pc measured from JWST/NIRCam imaging. The NIRSpec spectrum also reveals a broad H$\alpha$ component associated with an active nucleus, implying a black-hole mass of approximately $5\times10^8\,M_\odot$. The substantial black-hole mass relative to the stellar mass suggests that AGN feedback may have contributed to the early quenching, although a causal connection cannot be established from these observations alone. The rapid assembly and subsequent quiescence of GS-9209 are consistent with an earlier phase of intense, potentially dust-obscured star formation, as envisaged in models connecting luminous high-redshift DSFGs to forming spheroids. Such systems provide a valuable observational test of these models, without establishing a unique progenitor--descendant connection.

\rev{\citet{Ruffa2024} examine the distribution and kinematics of molecular gas in nearby early-type galaxies.} Molecular gas is detected in a significant minority of early-type galaxies, although the measured incidence depends on survey sensitivity. \rev{ATLAS$^{\rm 3D}$ reported a CO detection rate of $22\pm3\%$, with typical limiting molecular masses of order $10^7$--$10^8\,M_\odot$, depending on distance \citep{Young2011}. MASSIVE reported $25^{+5.9}_{-4.4}\%$ at a limiting gas fraction of roughly $0.1\%$ of stellar mass, corresponding to a few $10^8\,M_\odot$ or more for its massive galaxies (e.g., $3.2\times10^8\,M_\odot$ at $M_\star=10^{11.5}\,M_\odot$) \citep{Davis2019}. The similar detection rates are therefore not measurements above the same absolute molecular-mass limit.} Detected reservoirs across local ETG samples span roughly $10^7$--$10^9\,M_\odot$, with some more gas-rich systems. These masses are generally below those observed in luminous high-redshift DSFGs, but the comparison must account for differences in stellar mass, selection and evolutionary history. The local measurements are compatible with scenarios in which substantial gas consumption or removal accompanies the transition to quiescence, followed in some systems by later replenishment. They do not, by themselves, establish how much gas was removed or which physical mechanism was responsible.

The relevant comparison therefore concerns distributions rather than a single present-day gas fraction. The strongest constraints would come from models that simultaneously reproduce the stellar mass function, the fraction of quiescent galaxies, the observed duty cycle of luminous DSFGs and the incidence of molecular gas in nearby spheroids. Matching only one of those quantities permits very different formation histories. In particular, the low-redshift CO detection rate constrains the occurrence of gas replenishment only after its survey sensitivity, the gas survival time and the fraction of accreted material that becomes molecular have been specified.

A specific realization of the DSFG--spheroid connection is provided by the model of \citet{Cai2013}, in which luminous submillimetre galaxies at $z\gtrsim1.5$ are largely associated with the formation of massive spheroids. Star formation and black-hole accretion evolve together, with supernova and AGN feedback regulating the duration of the active phase. In the most massive systems, quasar feedback can terminate intense star formation on timescales of several hundred million years, while less massive systems may remain active for longer. This provides a physically motivated evolutionary path from dusty star formation to quiescence, although it does not imply that every DSFG follows the same history. Testing such models requires comparisons with the abundance, stellar ages and structural properties of quiescent galaxies at intermediate and high redshift, in addition to the properties of local descendants.

The molecular gas in ETGs is interesting for more than one reason. As emphasized by \citet{Ruffa2024}, ALMA kinematics are a powerful tool for measuring supermassive black-hole masses and for tracing the interplay between cold gas, nuclear \rev{fuelling}, and feedback. The same data also constrain the origin of the gas: settled rotating discs, filamentary structures associated with cooling atmospheres, and kinematically misaligned systems do not point to a single replenishment channel. \rev{The high-resolution studies surveyed by \citet{Ruffa2024} often target gas-rich or active systems, rather than a volume-limited population. Their detailed gas morphologies and kinematics diagnose plausible origin and feedback mechanisms but cannot, alone, establish the incidence or duration of those mechanisms in all ETGs.} This makes ETGs a useful consistency check on evolutionary scenarios. If DSFGs are important progenitors of massive quiescent galaxies, the descendant population must not only end up with the right stellar masses and number densities, but also with a plausible duty cycle for reaccreting or retaining small molecular reservoirs.

\rev{The DSFG--ETG comparison thus provides a population-level consistency test of evolutionary models. Local gas measurements alone cannot identify the high-redshift progenitors of individual ETGs.}

\section{What should be measured next? Four tests}

The preceding sections suggest four observational tests that would sharpen the physical interpretation of current DSFG samples.

In practice, the observing sample and the associated simulations must be selected together. An experiment designed around bright, easily identified targets may produce exquisite measurements of individual galaxies while providing little information about the frequency with which those systems occur. Conversely, an excellent census can leave the gas physics degenerate. The tests below therefore combine representative samples with follow-up measurements chosen for their discriminatory power.

\subsection{Test 1: dust visibility beyond redshift nine}

\rev{For spectroscopically confirmed galaxies at $z\gtrsim9$, UV/optical data and multi-band dust continuum measurements should be fitted jointly, including non-detections. As a worked example using Equations~(\ref{eq:dust}) and (\ref{eq:tdcmb}) and the opacity and cosmology of Figure~\ref{fig:cmbflux}, consider two unlensed, optically thin systems at $z=10$: one with $T_{\rm d,0}=20$ K and $M_{\rm d}=10^8\,M_\odot$, the other with $T_{\rm d,0}=50$ K and $M_{\rm d}=1.21\times10^6\,M_\odot$. Both give $S_{1.2\,\rm mm}\simeq23.3\,\mu$Jy (ALMA Band 6), but their predicted 0.87 mm fluxes (Band 7) are 30.0 and 44.8 $\mu$Jy. For an unresolved source, rms depths of 1 and 2\,$\mu$Jy in Bands 6 and 7, respectively, would separate these two fixed SED colours by more than $3\sigma$, assuming independent 5\% flux calibration uncertainties (treated as $1\sigma$ errors) and propagating the uncertainties in both bands. If the calibration uncertainties increase to 10\% in each band, the separation decreases to approximately $2.1$--$3.0\sigma$, depending on which model is assumed to be the true one. Reliable discrimination therefore requires both deep observations and accurate relative flux calibration. These are illustrative requirements, not estimates of ALMA integration times or guaranteed instrumental performance. At the corresponding rest-frame wavelengths (109 and 79 $\mu$m), optical thickness and temperature mixtures could invalidate the example; size constraints and longer-wavelength data would then be needed. Dust opacity is a potentially dominant model uncertainty, both in normalisation and shape \citep{Galliano2022}. The posterior should marginalise over plausible $\kappa_{850}$ and $\beta$ and, where possible, optical depth. A specified cold or warm parameter region could be disfavoured if its posterior probability falls below 5\% under stated priors and remains small for other plausible priors; otherwise the result is inconclusive.}

\subsection{Test 2: depletion times that survive changes in \texorpdfstring{$\alpha_{\rm CO}$}{alpha CO}}

\rev{Representative DSFGs spanning compactness and dynamical state should be observed in multiple CO transitions, including a low-$J$ line where accessible, together with a complementary gas-mass constraint and an SFR estimate. For lensed galaxies, fit the gas and SFR tracers in the source plane rather than forcing identical magnifications. Compare $t_{\rm dep}=M_{\rm mol}/{\rm SFR}$ at matched stellar mass and redshift. For example, a factor-of-two contrast corresponds to 0.30 dex in $\log_{10}t_{\rm dep}$; a difference of this size is distinguishable from zero at $3\sigma$ if its total standard error is below 0.10 dex (for approximately Gaussian errors). This is a target on the uncertainty of the population contrast, not on every galaxy. A trend should retain its sign and exclude zero at the adopted significance after marginalising over excitation, $\alpha_{\rm CO}$, SFR calibration and differential magnification. If the trend disappears under independently plausible gas or lens models, the observations do not establish a difference in star-formation efficiency.}

\subsection{Test 3: one selection model for radio, FIR, and number counts}

\rev{Forward models should reproduce radio and infrared luminosities, redshift distributions, and the relative contributions of star formation and AGN after applying the real survey selection, measurement noise and counterpart-matching procedure. Fit competing prescriptions for the infrared--radio relation (e.g., with and without explicit redshift dependence at fixed stellar mass), retaining radio non-detections in the likelihood. A useful validation is to reserve independent fields or flux bins and compare predicted radio/FIR counts, redshift distributions and detection fractions with the measurements and their covariance. A prescription is inadequate if the held-out statistics fall outside its joint 95\% predictive region; an intrinsic redshift trend is supported only if the evolving prescription improves out-of-sample predictive performance and the trend is distinguishable from zero after accounting for selection and AGN contamination. If both prescriptions predict the held-out data comparably well, the data do not distinguish them. The compilations of \citet{Galluzzi2025} and the Lockman Hole analysis \citep{Bonato2021MNRAS} offer starting points for such comparisons.}

\subsection{Test 4: the descendant consistency check}

\rev{The proposed DSFG--spheroid connection can be tested using the abundance and stellar mass distributions of DSFGs and quiescent galaxies at $z\gtrsim3$, including constraints on stellar ages from systems such as GS-9209 \citep{Carnall2023}. Starting from an intrinsic DSFG luminosity or mass function, an evolutionary model must predict the number of distinct descendants after accounting for the duration of the selected dusty phase, stellar mass growth and mass loss, mergers and the fraction that quenches. The lensed contribution, if used, must first be corrected for lens selection. Compare the predicted quiescent stellar mass function and age distribution in specified redshift and mass bins with independent measurements, including completeness and cosmic variance. A systematic overproduction or underproduction beyond the combined 95\% uncertainty region would disfavour the adopted evolutionary prescription; agreement is necessary but does not establish a unique ancestry. The molecular detection fractions and gas kinematics of local ETGs provide a further, separate check on any extension of the model that predicts late gas retention or replenishment. Such a comparison must apply the respective CO detection limits rather than treating every non-detection as gas-free.}

\section{Conclusions}

The seven papers collected in the \emph{Galaxies} Special Issue ``The Observation and Detection of Dusty Star-Forming Galaxies'' approach the dusty Universe from different observational perspectives. Together, these studies show that estimates of DSFG physical properties and population statistics depend on both the adopted physical models and the observational selection. At cosmic dawn, weak millimetre emission or modest UV attenuation does not necessarily imply a small dust reservoir: temperature, geometry, opacity, and CMB contrast all influence what is observed. Combining constraints on the stellar continuum with measurements sampling different parts of the far-infrared SED is therefore essential for distinguishing changes in dust abundance from changes in its visibility.

The same care is required when establishing the demographics of DSFGs. Radio and far-infrared surveys probe overlapping but different populations, while source counts and the infrared--radio relation depend on completeness, spectral assumptions, and AGN contamination. Gravitational lensing provides access to otherwise inaccessible sources, but also introduces selection effects and, in strongly lensed systems, possible differential magnification. Moreover, the slope of the background number counts directly affects the magnification signal. \rev{Population models such as those of \citet{Cai2013} and \citet{Hayward2013} illustrate how submillimetre counts can constrain galaxy evolution, but counts alone cannot identify the relative importance of different formation pathways.}

Molecular spectroscopy provides a further link between obscured luminosity and the gas available for star formation. Nevertheless, the interpretation of gas masses and depletion times remains sensitive to excitation, chemistry, and the adopted CO-to-H$_2$ conversion factor. The rapid assembly and early quenching inferred for some high-redshift quiescent galaxies, together with the molecular reservoirs observed in nearby early-type systems, offer complementary constraints on the proposed evolutionary connection between DSFGs and spheroids. Establishing this connection requires models that reproduce not only stellar masses, but also number densities, the duration of the dusty star-forming phase, and the subsequent evolution of the cold-gas reservoir.

The four observational tests discussed in this review address these uncertainties through joint dust measurements at very high redshift, \rev{molecular-gas diagnostics tested against excitation, CO-to-H$_2$ conversion and differential magnification uncertainties}, forward modelling of radio and far-infrared selection, and comparisons with quiescent populations across cosmic time. More sensitive ALMA observations, JWST spectroscopy, and deep radio surveys will make such tests increasingly powerful, provided their selection functions and modelling uncertainties are treated consistently. The resulting progress should allow us to distinguish more reliably between genuine changes in galaxy properties and differences introduced by the ways in which galaxies are detected and \rev{characterised}.

\vspace{6pt}
\ifMDPI

  \funding{Not applicable.}
  \institutionalreview{Not applicable.}
  \informedconsent{Not applicable.}
  \dataavailability{No new observational data were generated for this review.}
  \acknowledgments{M.B. acknowledges support from INAF under the ``A systematic search for ultra-bright high-z strongly lensed galaxies in Planck catalogues'' mini-grant and the ``Bayesian AI-driven Real-time Inference for Statistically Tractable Astronomy (BARISTA)'' Curiosity Techno grant. \rev{We thank the anonymous reviewers for their constructive comments and suggestions.}}
  \conflictsofinterest{M.B. and M.M. served as Guest Editors of the Special Issue discussed in this review. The manuscript was prepared as an invited Review.}
\else
  \section*{Funding}
  Not applicable.
  \section*{Institutional Review Board Statement}
  Not applicable.
  \section*{Informed Consent Statement}
  Not applicable.
  \section*{Data Availability Statement}
  No new observational data were generated for this review.
  \section*{Acknowledgments}
  M.B. acknowledges support from INAF under the ``A systematic search for ultra-bright high-z strongly lensed galaxies in Planck catalogues'' mini-grant and the ``Bayesian AI-driven Real-time Inference for Statistically Tractable Astronomy (BARISTA)'' Curiosity Techno grant. \rev{We thank the anonymous reviewers for their constructive comments and suggestions.}
  \section*{Conflicts of Interest}
M.B. and M.M. served as Guest Editors of the Special Issue discussed in this review. The manuscript was prepared as an invited Review.
\fi

\ifMDPI\reftitle{References}\fi

\ifMDPI\PublishersNote{}\fi
\end{document}